\documentclass[journal,twocolumn,10pt]{IEEEtran}
\usepackage{textcomp}
\usepackage{stfloats}
\usepackage{url}
\usepackage{graphicx}
\usepackage{verbatim}
\usepackage{upgreek}
\usepackage{amssymb,amsmath}
\usepackage{color}
\usepackage{epstopdf}
\usepackage{bm}
\usepackage{cite}
\usepackage{array,color}
\usepackage{algorithm}
\usepackage{algpseudocode}
\usepackage{amsmath}
\usepackage{amsfonts}
\usepackage{amsthm}
\usepackage{graphics}
\usepackage{epsfig}
\usepackage{soul}
\usepackage{gensymb}
\soulregister\cite7
\soulregister\ref7
\usepackage{tabularx}
\usepackage{booktabs}
\usepackage{subfigure}
\usepackage{setspace}

\begin{document}

\title{Cognitive Digital Twins for Low-Altitude Networks: Environment-Aware Radio Modeling and Proactive Network Control}

\author{Xinyi Wang,~\IEEEmembership{Member,~IEEE}, Silu~Zhao, Le~Zhao, Yining~Wang, \\ Jing~Jin, Bin~Li, and Zesong~Fei,~\IEEEmembership{Senior~Member,~IEEE}

\thanks{Xinyi Wang, Silu Zhao, Le Zhao, Yining Wang, and Zesong Fei are with the School of Information and Electronics, Beijing Institute of Technology, Beijing 100081, China (E-mail: bit\_wangxy@163.com, siluzhao12@163.com, tobin\_zhao@outlook.com, wang\_yining325@163.com, feizesong@bit.edu.cn).}
\thanks{Jing Jin is with China Mobile Research Institute, Beijing 100033, China, (e-mail: jinjing@chinamobile.com).}
\thanks{Bin Li is with the School of Computer Science, Nanjing
University of Information Science and Technology, Nanjing 210044, China
(e-mail: bin.li@nuist.edu.cn).}
}



\maketitle

\begin{abstract}
Low-altitude wireless networks operate in highly dynamic three-dimensional environments, where radio propagation is strongly coupled with surrounding geometry and network configuration. Conventional measurement-triggered adjustment may therefore incur considerable signaling and training overhead. This article develops a three-layer digital twin framework for self-governing low-altitude networks, which consists of the physical environment twin, radio environment twin, and network decision twin. The three layers jointly support environmental perception, radio-state prediction, virtual evaluation of candidate actions, and proactive network control, thereby extending conventional state-synchronized DTs toward cognitive decision support. We particularly focus on the evolution of the radio twin from static radio maps toward 3D-aware, interference-aware, differentiable, and action-aware models, which enables predictive mobility optimization, beam management, and joint beamforming and handover. We further discuss several open challenges, including continual twin updating under incomplete and time-varying environmental knowledge, trustworthy decision making under prediction uncertainty, and coordinated optimization of coupled network actions under real-time complexity constraints.
\end{abstract}


\section{Introduction}

\IEEEPARstart{T}{he} rapid development of aerial logistics, infrastructure inspection, emergency communications, and UAV-assisted networking is extending wireless systems into low-altitude three-dimensional spaces. Compared with terrestrial networks, low-altitude systems experience faster 3D mobility, more frequent LoS/NLoS transitions, and stronger coupling between environmental geometry and radio propagation. Conventional network operation largely relies on measurements acquired after channel states vary, followed by beam adaptation and handover. Such reactive operation can incur substantial signaling overhead and decision latency in highly dynamic environments.

Digital twins (DTs) provide a promising foundation for more predictive network operation by creating synchronized digital counterparts that support monitoring, simulation, prediction, and optimization \cite{Wu2021IoT, Bariah2023CM, Tao2024WCM}. Existing network DT studies, however, mainly emphasize network topology, protocol states, resource usage, and lifecycle management \cite{Wu2021IoT, Bariah2023CM}. For low-altitude networks, this is not sufficient, as communication performance is directly shaped by buildings, terrain, UAV altitude, interference, and network control actions. The twin should therefore capture not only the current network state, but also the relationship between physical environment and radio propagation, as well as the effect of candidate network actions.

Channel knowledge maps (CKMs) provide an important basis for such environment-aware radio modeling by associating location and environmental context with site-specific channel knowledge, thereby reducing reliance on repeated real-time CSI acquisition \cite{Zeng2021WCM}. However, conventional CKMs are mainly intended for channel state information reconstruction, while a self-governing low-altitude network requires richer radio information that accounts for altitude-dependent propagation and interference, provides continuous information suitable for optimization, and characterizes the radio effects of network actions. These requirements motivate the progression considered in this article, from 3D and interference-aware radio modeling to differentiable and action-conditioned radio twins.

Based on this perspective, we organize the low-altitude DT into three tightly coupled layers: the physical environment twin, radio environment twin, and network decision twin. The physical twin provides geometric environmental context; the radio twin predicts location- and configuration-dependent radio states; and the network decision twin evaluates candidate mobility and communication actions prior to physical execution. The three components thus provide a direct link between environmental representation, radio prediction, and network control.

The remainder of the article follows this structure. We first examine the limitations of conventional DTs for low-altitude networking and introduce the three-layer architecture. We then discuss the development of radio-twin models from 3D and interference-aware representations to differentiable and action-conditioned models, followed by their application to trajectory optimization, beam management, and joint beamforming and handover. The article concludes with open issues related to online twin updating, trustworthy decision making under uncertainty, and computationally tractable coordination of coupled network actions.

\section{Limitations of Conventional Digital Twins in Low-Altitude Networks}

\begin{figure*}
 \centering
 \includegraphics[width=7 in]{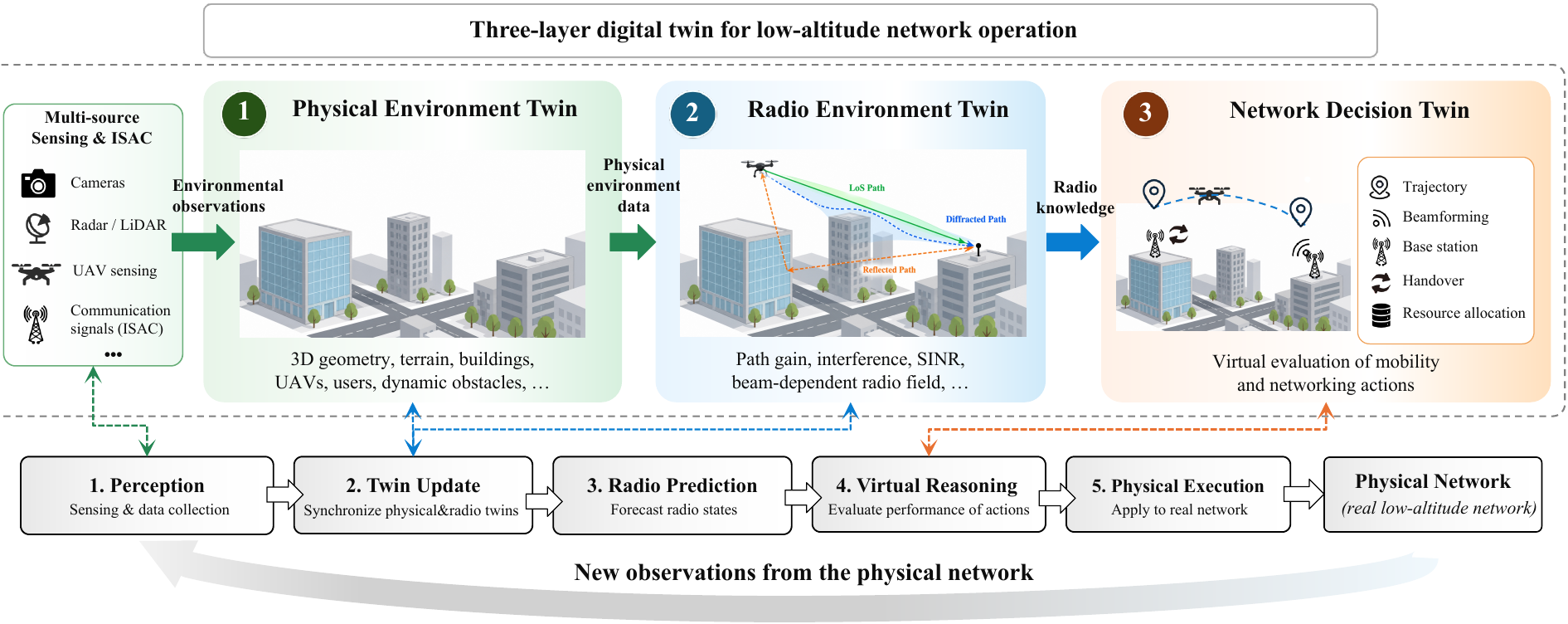}
 \caption{Three-layer cognitive digital twin architecture and closed-loop operation for low-altitude networks.}
 \label{three_layer}
\end{figure*}

Conventional digital twins mainly represent network topology, traffic, protocol states, resource utilization, and the synchronization between physical and virtual systems. These functions are well suited to network monitoring and management, but low-altitude wireless systems impose additional requirements because their radio conditions are strongly affected by three-dimensional geometry, rapid mobility, and network actions. In particular, the following three limitations are significant, which restrict the ability of conventional DTs to provide the context awareness, predictive modeling, and action evaluation required for cognitive network operation.

\subsection{Limited Representation of Physical–Radio Coupling}

Low-altitude radio conditions are highly environment-dependent. UAVs at similar distances from a base station may experience substantially different channels because of blockage, reflection, diffraction, and LoS/NLoS transitions. Altitude variations further change visibility and multipath geometry \cite{Khawaja2019survey}. Consequently, network-state replication alone cannot provide the site-specific radio information required for low-altitude operation. Recent wireless DT studies have therefore begun to incorporate explicit mappings between physical environments and channel characteristics \cite{Wang2025CM}.

\subsection{Limited Adaptation to Time-Varying Environments}

Digital twins are expected to remain synchronized with their physical counterparts, yet maintaining an up-to-date representation becomes difficult when the underlying environment changes rapidly \cite{Loubany2025ACCESS}. In low-altitude networks, UAV mobility, moving users, temporary blockers, and time-varying interference can invalidate previously constructed environmental and radio models. A twin established from static or infrequently updated information may therefore become inconsistent with the conditions encountered during operation.

\subsection{Limited Support for Action-Dependent Prediction}

Most existing network twins focus on reproducing, emulating, or optimizing the system under a given configuration, whereas the radio consequences of alternative mobility or communication actions are less explicitly represented \cite{Tao2024WCM}. This limitation is critical in multi-antenna low-altitude networks, where different beamforming vectors, serving base stations, or UAV trajectories can lead to markedly different connectivity even when the physical environment is unchanged.

Supporting proactive control therefore requires radio models that can evaluate candidate configurations prior to implementation. Such models should characterize the radio response to alternative UAV positions, beamforming vectors, or BS associations, providing the information needed for trajectory planning, beam management, and handover decisions.

\section{A Three-Layer Cognitive Digital Twin Architecture for Low-Altitude Networks}

The above limitations motivate a low-altitude digital twin that goes beyond network-state replication. We consider a digital twin architecture composed of three coupled components: the physical environment twin, radio environment twin, and network decision twin, which respectively support environmental representation, radio-state prediction, and action evaluation. Their interaction forms a closed loop between physical observation, digital representation, network decision, and subsequent execution.

\subsection{Overall Architecture}

As illustrated in Fig. \ref{three_layer}, the three layers collectively implement the basic cognitive functions required for closed-loop network operation. The physical environment twin maintains contextual awareness of the surrounding environment; the radio environment twin provides predictive knowledge of environment- and action-dependent radio conditions; and the network decision twin evaluates alternative actions before they are executed.

Information flows from environmental representation to radio-state prediction and finally to network control. Measurements and execution outcomes are fed back to update the corresponding twins, allowing the digital representation to remain aligned with the physical network. This closed-loop structure provides the architectural basis for predictive and cognitive low-altitude networking.

\begin{figure*}
 \centering
 \includegraphics[width=7 in]{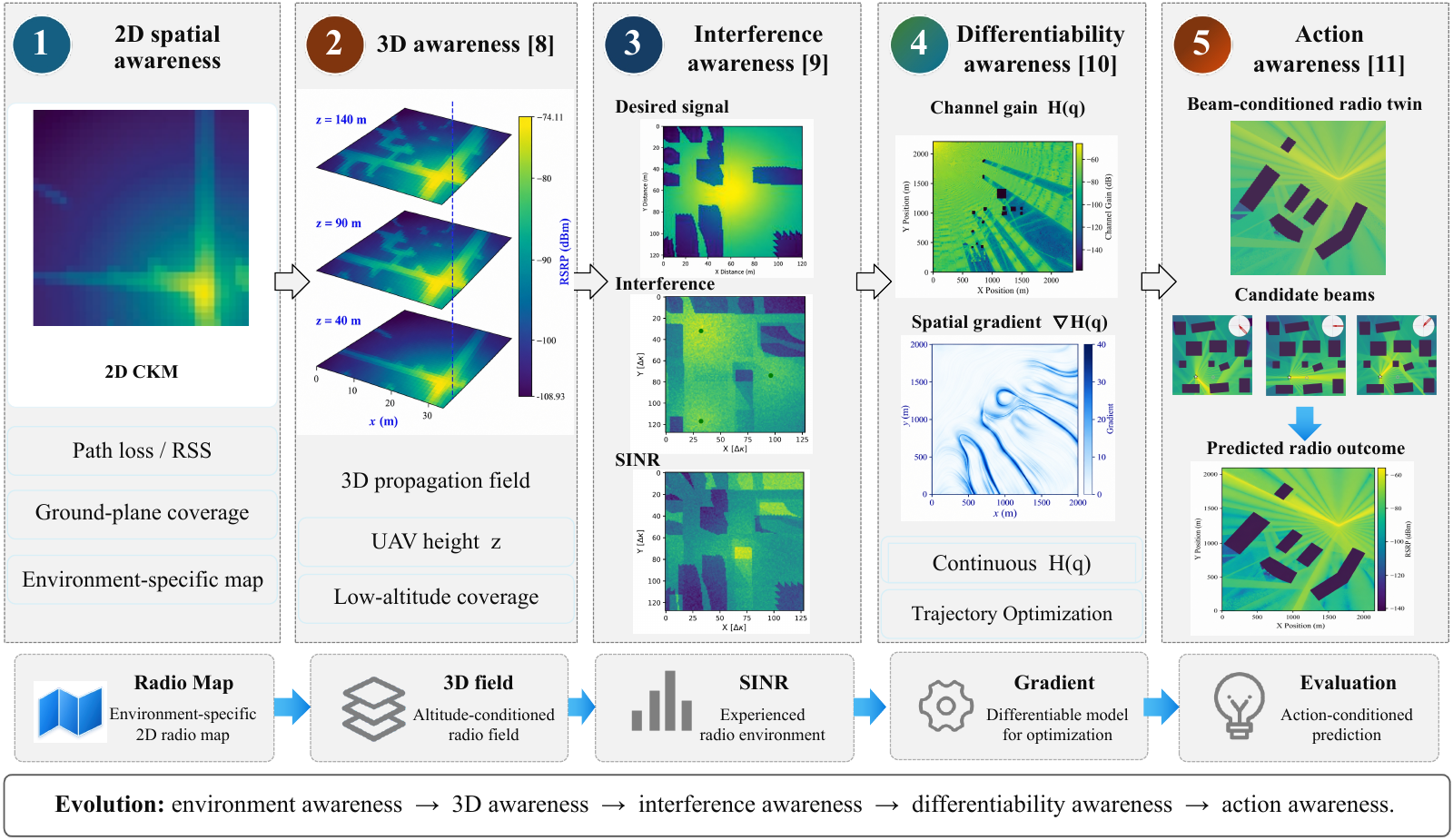}
 \caption{Representative radio-twin modeling capabilities for low-altitude networks.}
 \label{radio_twin}
\end{figure*}

\subsection{Physical Environment Twin}

The physical environment twin represents the three-dimensional geometry and dynamic entities that affect UAV mobility and wireless propagation, including buildings, terrain, base stations, UAVs, users, and temporary obstacles. Geographic and infrastructure information can be used for initialization, while cameras, LiDAR, radar, and ISAC measurements can provide updates when the environment changes.

This representation supplies the geometric information required to determine blockage, visibility, and dominant propagation paths, and therefore provides the environmental basis for subsequent radio modeling.

\subsection{Radio Environment Twin}

Built upon the physical environment twin, the radio environment twin maps environmental context and network configurations into radio knowledge, such as path gain, received power, interference, SINR, and beam-dependent radio fields. Unlike generic statistical channel models, it is intended to provide site-specific radio information at different locations and under different network configurations.

Its functionality depends on the information represented by the model. As discussed in Section IV, radio twins can incorporate three-dimensional propagation, interference, continuous spatial variation, and network-action dependence, allowing them to support increasingly sophisticated network optimization tasks.

\subsection{Network Decision Twin}

The network decision twin uses predicted environmental and radio states to evaluate candidate mobility and communication actions. Depending on the control task, these actions may include UAV positions or trajectories, beamforming vectors, serving-BS associations, handover decisions, and resource configurations.

Instead of applying all candidate actions directly to the physical network, their expected consequences can first be assessed using the corresponding twin models. The selected action is then implemented in the physical system, and the resulting observations provide new information for subsequent twin updates.

\begin{table*}[t]
\centering
\caption{Representative Radio-Twin Capabilities for Low-Altitude Networks}
\label{radio_twin_table}
\renewcommand{\arraystretch}{1.3}
\setlength{\tabcolsep}{4pt}
\small

\begin{tabularx}{\textwidth}{
    >{\raggedright\arraybackslash}p{2.5cm}
    >{\raggedright\arraybackslash}p{3.6cm}
    >{\raggedright\arraybackslash}p{3.8cm}
    >{\raggedright\arraybackslash}X
    >{\raggedright\arraybackslash}p{2.7cm}
}
\toprule
\textbf{Evolution Stage} &
\textbf{Radio Intelligence} &
\textbf{Native Capability} &
\textbf{Practical Use} &
\textbf{Representative Work} \\
\midrule

2D awareness &
Spatial radio variation over a 2D area &
Estimate radio conditions at different ground locations &
2D Coverage evaluation &
Conventional CKM~\cite{Zeng2021WCM} \\

3D awareness &
Altitude-dependent radio variation in 3D space &
Estimate radio conditions across UAV positions and heights &
3D radio environment characterization for aerial users &
3D-RadioDiff~\cite{3D-RadioDiff} \\

Interference awareness &
Interference strength and SINR distribution &
Predict quality of experience beyond desired-signal strength &
Interference-aware link assessment and network optimization &
IMNet~\cite{IMNet} \\

Differentiability &
Continuous radio variation with respect to position &
Obtain spatial gradients of radio conditions &
Gradient-based trajectory and resource optimization &
Differentiable CKM~\cite{Zhao2026IoT} \\

Action awareness &
Radio response under different network actions &
Predict radio outcomes for candidate actions &
Evaluate candidate beamforming strategies before execution &
BeamCKMDiff~\cite{Zhao2026INFOCOM} \\

\bottomrule
\end{tabularx}
\end{table*}

\section{Radio Twin Capability Evolution for Low-Altitude Networks}

The radio environment twin relates environmental context and network configuration to site-specific radio conditions. For low-altitude networks, this requires more than conventional two-dimensional radio mapping. The following subsections consider four extensions: three-dimensional representation, interference-aware modeling, differentiable radio modeling, and action-conditioned prediction. Fig. \ref{radio_twin} and Table \ref{radio_twin_table} summarize their respective modeling functions and practical uses.

\subsection{Three-Dimensional Radio Representation}

Conventional CKMs typically describe path loss, received signal strength, or related radio quantities over a two-dimensional ground plane. Such a representation is insufficient for aerial users because changes in altitude affect blockage, LoS availability, and multipath structure \cite{Khawaja2019survey}.

A 3D-aware radio twin should therefore characterize radio conditions jointly over horizontal position and altitude. However, directly constructing dense three-dimensional radio maps through ray tracing can be computationally expensive, while measurement-driven interpolation requires large amounts of samples across different heights. The 3D-RadioDiff model \cite{3D-RadioDiff} addresses this issue by conditioning the radio-map generation process on both environmental geometry and UAV altitude, allowing radio conditions to be reconstructed at different heights with reduced reliance on dense on-site measurements.

\subsection{Interference-Aware Radio Representation}

Desired-signal strength alone does not fully characterize the radio conditions experienced by a user. External or non-cooperative interference can cause a substantial mismatch between the predicted serving-signal level and the actual link quality.

IMNet \cite{IMNet} incorporates this effect by combining environment-derived desired-signal information with radio measurements. The expected desired-signal map is firstly inferred from environmental and base-station information; while its discrepancy with measurements is then exploited to reconstruct the spatial interference distribution and derive a corresponding SINR map. IMNet achieves an interference-map NMSE below -20 dB, with improvements of more than 10 dB over conventional interpolation and more than 5 dB over representative neural-network baselines.

\begin{figure*}
 \centering
 {\includegraphics[width=7 in]{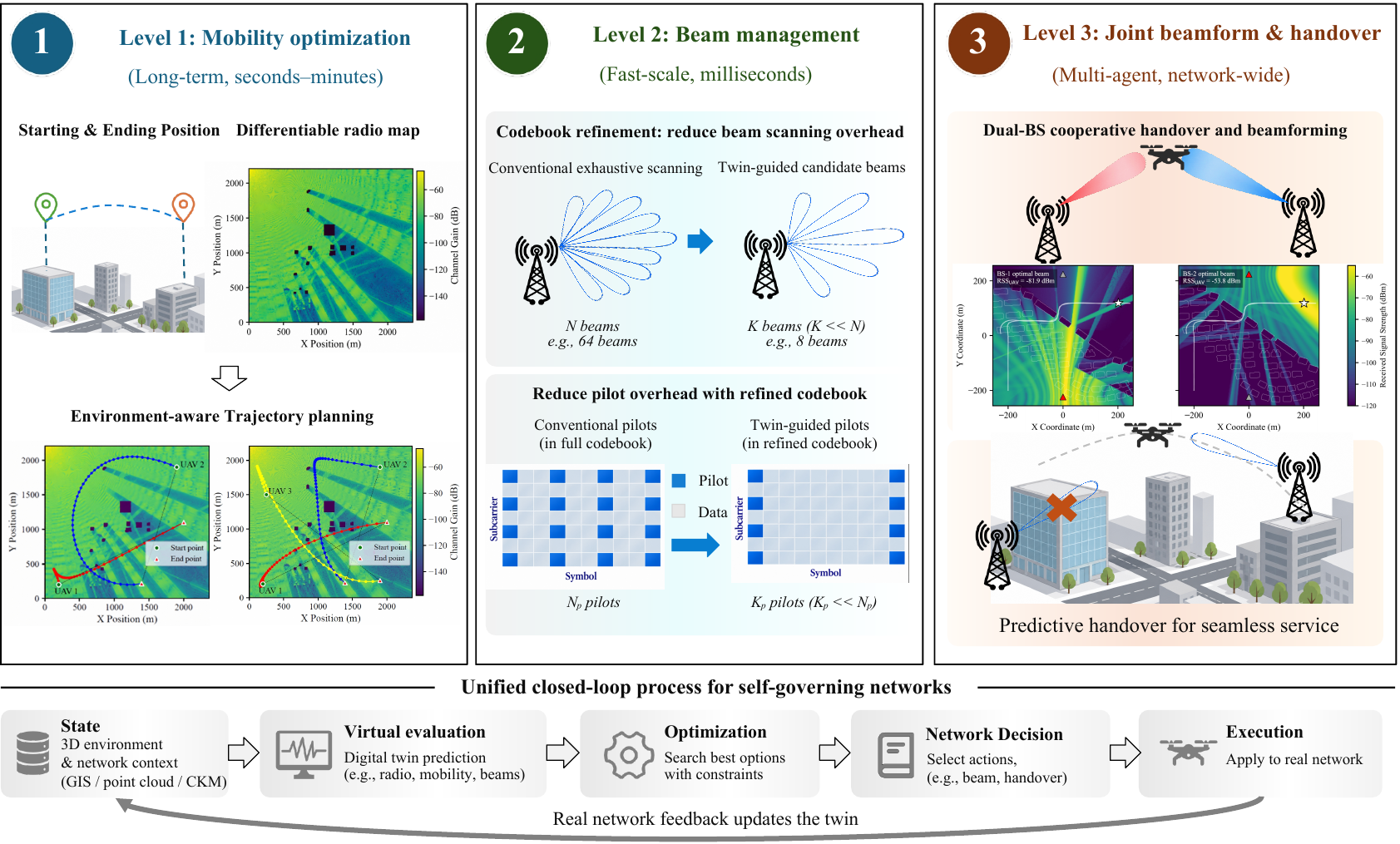}}
 \caption{Twin-assisted network decision making for UAV mobility, beam management, and predictive handover.}
 \label{decision}
\end{figure*}

\subsection{Differentiable Radio Modeling}

MMost image-based CKMs provide radio values on discrete spatial grids. Although suitable for radio-state lookup, such representations are less convenient for continuous optimization, where the variation of radio quality with respect to position is also required.

The differentiable CKM framework \cite{Zhao2026IoT} addresses this limitation by representing the channel as a continuous function of UAV coordinates and environment features. Since the predicted channel is differentiable with respect to position, spatial gradients can be directly obtained and supplied to trajectory or resource optimizers. This provides a direct interface between radio-environment modeling and gradient-based network optimization without requiring a separate interpolation stage.

\subsection{Action-Conditioned Radio Prediction}

Radio conditions are determined not only by the physical environment and user position, but also by network configuration. In multi-antenna systems, different beamforming vectors can lead to markedly different spatial power distributions even when the propagation environment remains unchanged.

BeamCKMDiff \cite{Zhao2026INFOCOM} incorporates the continuous beamforming vector together with environment topology and base-station information. The model learns the dependence of spatial signal strength on both environmental geometry and beam configuration, allowing radio maps to be generated for different candidate beams. These predictions can be used to compare beam configurations in the digital domain before a reduced set is tested over the air.

\section{Twin-Assisted Network Decision Making}

In the proposed cognitive digital twin framework, cognition is reflected primarily in the ability to evaluate the radio consequences of candidate actions before they are physically executed. Fig. \ref{decision} illustrates three representative uses considered in this article: trajectory optimization, beam management, and joint beamforming and handover. These examples differ in control timescale and decision variable, but all rely on site-specific radio information provided by the twin.

\subsection{Mobility Optimization}

Conventional UAV trajectory optimization often relies on statistical channel models in which link quality is mainly determined by distance or elevation angle. Such models are analytically convenient, but they cannot capture location-specific blockage and reflection caused by surrounding buildings. As a result, two geometrically similar trajectories may experience very different communication conditions.

The differentiable CKM in \cite{Zhao2026IoT}, provides a continuous mapping from UAV coordinates and environmental features to channel quality. In addition to predicting the channel value at an arbitrary position, the model allows the spatial derivative of the channel with respect to UAV location to be obtained directly. These gradients can be incorporated into the trajectory optimizer together with mobility constraints, avoiding repeated interpolation over a discrete radio map. The optimized trajectory tends to steer the UAV away from severe shadowing regions while exploiting locations with favorable propagation, leading to more than 30\% improvement in average communication rate compared with trajectory optimization based on conventional statistical channel models.

This example also illustrates why differentiability is distinct from three-dimensional radio prediction. A 3D radio map provides channel values at candidate locations, whereas a differentiable radio model additionally supplies local directional information required by continuous optimization.

\subsection{Beam Management}

Beam refinement in highly directional systems usually requires the BS to transmit a sequence of candidate beams, followed by user-side measurement and feedback. This procedure is reliable but may incur significant training overhead when the UAV moves rapidly and the suitable beam changes frequently.

A first use of the radio twin is to reduce the beam search space. Environmental geometry, UAV location, and prior radio information can be used to identify a subset of promising beam directions, so that only a limited number of codewords need to be tested over the air. This retains compatibility with conventional codebook-based beam management while reducing beam-sweeping overhead.

A further step is direct beamforming prediction. In \cite{Wang2026WCL}, the environmental representation and precise transmitter–receiver coordinates are jointly encoded to generate a continuous beamforming vector rather than a codebook index. Because the model is conditioned on the surrounding geometry, it can account for both LoS propagation and dominant reflected paths under NLoS conditions. The predicted beam can therefore be used as an initial beamforming solution or to define a small local search region for subsequent refinement.

From a network-operation perspective, these two approaches correspond to different levels of reliance on the twin: one narrows the physical search space, whereas the other directly predicts the beamforming configuration. In both cases, the purpose is to reduce repeated over-the-air beam trials while preserving adaptation to the actual propagation environment.

\subsection{Joint Beamforming and Predictive Handover}

Beam optimization alone may not be sufficient when the currently serving BS becomes unfavorable. In a multi-BS low-altitude network, the preferred association depends on the radio condition achievable after beam optimization, while the optimal beam itself depends on the selected BS. Beamforming and handover should therefore be considered jointly instead of as two independent procedures.

The action-conditioned radio twin provides a practical way to perform this joint evaluation. For each candidate BS, the corresponding environment and BS location are combined with the beamforming vector to generate a beam-dependent CKM. The beamforming vector can then be optimized separately for each candidate BS, resulting in a predicted spatial radio distribution under its optimized beam. The two CKMs shown in the third column of Fig. \ref{decision} illustrate this process for BS 1 and BS 2 at a representative UAV position. The best radio field attainable from each BS after beam optimization is respectively examined, which makes it possible to compare candidate associations before an actual handover is initiated.

This capability is particularly useful when the UAV trajectory is known or can be predicted over a short horizon. Instead of waiting until the desired signal strength falls below a predefined threshold, the network can examine the predicted radio conditions along the upcoming trajectory and identify the point at which the candidate BS is expected to provide a more reliable link. The handover can then be initiated sufficiently early to accommodate the required beam search and switching delay.

\begin{figure}
 \centering
 {\includegraphics[width=3.5 in]{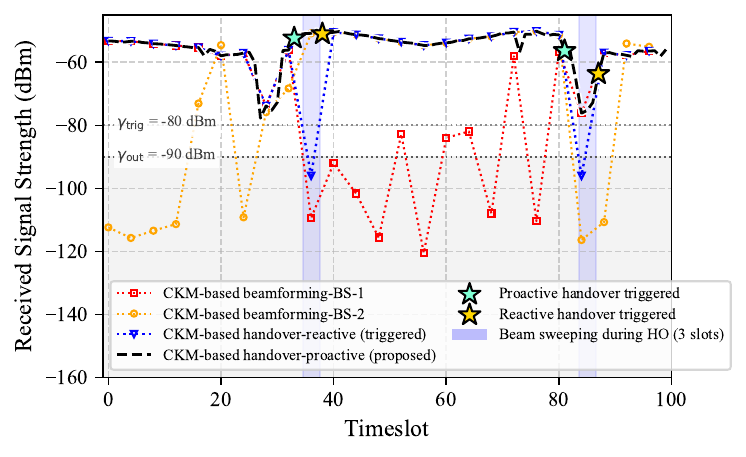}}
 \caption{Received signal strength during UAV handover under reactive and CKM-assisted proactive strategies.}
 \label{handover}
\end{figure}

Fig. \ref{handover} illustrates the resulting difference between reactive and proactive handover. The simulation configuration follows that in \cite{zhao2026jstsp}, where the UAV flies over a 100-second mission period and the trajectory is discretized into 100 equal time slots. Two BSs are deployed to serve the moving UAV, and the BeamCKM-based beamforming vectors of the serving and neighboring BSs are optimized at each slot. For the reactive scheme, handover evaluation is triggered only when the received signal strength (RSS) of the serving BS falls below a predefined threshold or exhibits a sufficiently large drop between two consecutive slots. By contrast, the proactive scheme performs candidate-link evaluation in the digital domain once the handover evaluation is triggered: BeamCKM is used to optimize the beamforming vectors of both the serving and candidate BSs, and their predicted RSS are compared. The candidate BS is selected when its predicted link quality exceeds that of the serving BS by a prescribed hysteresis margin, thereby allowing the target beam to be prepared before the actual association transfer.

As shown in Fig. \ref{handover}, the reactive strategy initiates handover only after noticeable degradation of the serving link. Since beam sweeping and handover execution require additional time, the received signal may continue to decrease during this interval and may temporarily cross the outage threshold. In the proactive scheme, the candidate BS and its beam are determined through BeamCKM-based virtual evaluation before the physical handover is completed. This advances the effective switching time and maintains the received signal above the outage level, thereby avoiding the temporary link interruption observed under the reactive strategy.

\section{Open Challenges and Future Directions}

Although digital twins have shown strong potential for predictive and self-governing low-altitude networks, several challenges remain before they can support large-scale and real-time deployment. Future research should focus not only on improving prediction accuracy, but also on maintaining twin validity in dynamic environments, quantifying prediction uncertainty, and extending twin-enabled decisions across multiple network layers.

\subsection{Continual Twin Update under Incomplete and Time-Varying Environmental Knowledge}

Even when coarse geographic or 3D maps are available, the physical environment required for accurate radio twinning is rarely known perfectly in advance. Existing maps may be outdated or lack radio-relevant details, while temporary objects such as vehicles, construction facilities, vegetation changes, and other transient blockers can continuously alter LoS conditions and multipath propagation. Therefore, the key issue is not simply whether an environment map exists, but whether the twin remains sufficiently accurate for network decision making as the physical environment evolves.

The main challenge is to maintain timely consistency among the physical environment twin, radio environment twin, and network decision model with limited sensing, communication, and computation overhead. Environmental changes should be detected selectively and incorporated through incremental updates, rather than triggering full reconstruction or model retraining. Moreover, the system must determine when, where, and what to sense, since unnecessary sensing increases overhead while insufficient sensing may leave decision-critical twin errors undetected.

Future DT systems should therefore evolve toward an adaptive sense–update–reason–act loop, where sensing is triggered by twin uncertainty and decision relevance rather than performed uniformly. In this way, sensing becomes an integral part of self-governing network operation instead of merely a mechanism for periodic twin synchronization \cite{Luo2026IoT}.

\subsection{Trustworthy Twin-Based Decision Making under Uncertainty}

Digital twins inevitably contain prediction errors caused by sparse measurements, model mismatch, outdated environmental information, and imperfect generalization to unseen conditions. For self-governing operation, the key issue is not only the average prediction accuracy of the twin, but also whether a specific prediction is sufficiently reliable to support a network decision \cite{Chen2026TMC}.

The challenge is therefore to propagate twin uncertainty into decision making. In addition to a predicted channel, SINR, or action outcome, the twin should provide a measure of confidence and quantify how prediction uncertainty may affect the selected action. For example, two candidate trajectories may have similar predicted rates, while one relies on radio predictions in a poorly observed region and therefore involves substantially higher decision risk.

Trustworthy twin-based operation should further determine when virtual prediction is sufficiently reliable, when additional measurements are required, and when the network should fall back to conservative physical probing. Such uncertainty-aware mechanisms are essential for ensuring that the reduction in measurement overhead achieved by digital twins does not come at the cost of unreliable physical actions.

\subsection{Coordinated Network Control under Real-Time Constraints}

The current examples in this article mainly consider individual or pairwise decisions, such as trajectory optimization, beamforming, and beamforming-assisted handover. In practice, however, these decisions are strongly coupled. UAV movement changes future channel conditions and handover timing, while beamforming and association jointly determine received power and interference.

A key challenge is therefore to move from isolated twin-assisted decisions toward joint multi-domain decision making. The difficulty is that coupling multiple control variables greatly enlarges the state and action spaces and may make exhaustive virtual evaluation computationally prohibitive, especially under the short decision timescales of low-altitude networks.

As a result, future DT-enabled control should balance decision coupling and computational tractability. Promising directions include hierarchical decision making across different timescales, task-oriented twin representations that retain only decision-relevant states, and selective virtual evaluation of the most influential action combinations. The goal is not to optimize every network variable jointly, but to identify which decisions should be coupled and at what timescale to achieve practical self-governing operation.

\section{Conclusion}

This article investigated cognitive digital twin-enabled low-altitude networks from the perspectives of environmental representation, radio modeling, and network decision making. A three-layer framework consisting of the physical environment twin, radio environment twin, and network decision twin was introduced, with particular emphasis on the role of the radio twin in supporting environment-aware network operation. We further discussed several representative radio-twin models, including 3D-aware, interference-aware, differentiable, and action-conditioned approaches, and illustrated their applications to UAV trajectory optimization, beam management, and predictive handover. These examples demonstrate the potential of digital twins to reduce dependence on repeated physical measurements and to support more proactive network control. Further research is still required on continual twin updating, trustworthy decision making under prediction uncertainty, and coordinated network control under real-time constraints.

\bibliographystyle{IEEEtran}%
\bibliography{bib/bibfile}

\vfill

\end{document}